\documentclass[longauth]{aa}    

\usepackage{graphicx}
\usepackage{txfonts}
\usepackage{lipsum}
\usepackage{subcaption}         
\usepackage{lscape}             
\usepackage{placeins}           
                                
\usepackage{hyperref}

\usepackage{soul}
\usepackage{xcolor}
\usepackage{float}
\usepackage{bm}
\usepackage{capt-of}

\makeatletter
\renewcommand{\@fnsymbol}[1]{%
	\ensuremath{%
		\ifcase#1
		\or \star
		\or \dagger
		\or \ddagger
		\or \mathsection
		\or \mathparagraph
		\or \|
		\or **
		\or \dagger\dagger
		\or \ddagger\ddagger
		\else \@ctrerr
		\fi
	}%
}
\makeatother

\begin{document}

   \title{Which way does Sgr A* spin? \\ A dynamical route through S301}
    

%
	\authorrunning{GRAVITY Collaboration}
	\author{GRAVITY Collaboration
			\thanks{
					GRAVITY is developed in collaboration by MPE / LIRA of Paris Observatory / CNRS / Sorbonne Université / Univ. Paris Diderot / IPAG of Université Grenoble Alpes / MPIA / Univ. of Cologne / CENTRA - Centro de Astrofísica e Gravitação / ESO. 
			},
		R. P. Silva\inst{\ref{ref:Porto},\ref{ref:CENTRA},\ref{ref:Coimbra}} \thanks{Corresponding author: rpdasilva@fe.up.pt}
		\and K.~Abd El Dayem\inst{\ref{ref:LIRA}}
		\and N.~Aimar\inst{\ref{ref:Porto},\ref{ref:CENTRA}}
		\and A.~Berdeu\inst{\ref{ref:ESOGarching},\ref{ref:LIRA}}
		\and G.~Bourdarot\inst{\ref{ref:MPE}}
		\and W.~Brandner\inst{\ref{ref:MPIA}}
		\and Y.~Cao\inst{\ref{ref:MPE}}
		\and A. C. M. Correia\inst{\ref{ref:Coimbra},\ref{ref:LTE}}
		\thanks{Corresponding author: acor@uc.pt}
		\and C.~Correia\inst{\ref{ref:Porto},\ref{ref:CENTRA}}
		\and Q.~D'Amato\inst{\ref{ref:inafroma}}
		\and R.~Davies\inst{{\ref{ref:MPE}}}
		\and D.~Defr{\`e}re\inst{\ref{ref:KUL}}
		\and A.~Drescher\inst{\ref{ref:IPAG}}
		\and F.~Eisenhauer\inst{\ref{ref:MPE},\ref{ref:TUM}}
		\and M.~Fabricius\inst{\ref{ref:MPE}}
		\and H.~Feuchtgruber\inst{\ref{ref:MPE}}
		\and S.~Flesch\inst{\ref{ref:MPE}}
		\and N.~M.~F{\"o}rster~Schreiber\inst{\ref{ref:MPE}}
		\and A.~Foschi\inst{\ref{ref:LIRA}}
		\and Q.~Fournier\inst{\ref{ref:MPE}}
		\and P.~Garcia\inst{\ref{ref:Porto},\ref{ref:CENTRA}}
		\thanks{Corresponding author: pgarcia@fe.up.pt}
		\and R.~Garcia~Lopez\inst{\ref{ref:UCD}}
		\and R.~Genzel\inst{\ref{ref:MPE},\ref{ref:Berkeley}}
		\and S.~Gillessen\inst{\ref{ref:MPE}}
		\and F.~Gont{\'e}\inst{\ref{ref:ESOGarching}}
		\and X.~Haubois\inst{\ref{ref:ESOChile}}
		\and S.F.~H{\"o}nig\inst{\ref{ref:Southampton}}
		\and L.~C.~Ho\inst{\ref{ref:kavlichina},\ref{ref:unichina}}
		\and M.~Houll{\'e}\inst{\ref{ref:IPAG}}
		\and S.~Joharle\inst{\ref{ref:MPE}}
		\and J.~Kammerer\inst{\ref{ref:ESOGarching}}
		\and A.~Kaufer\inst{\ref{ref:ESOChile}}
		\and P.~Kervella\inst{\ref{ref:LIRA},\ref{ref:FCLA}}
		\and J.~Kolb\inst{\ref{ref:ESOGarching}}
		\and L.~Kreidberg\inst{\ref{ref:MPIA}}
		\and L.~Labadie\inst{\ref{ref:Cologne}}
		\and S.~Lacour\inst{\ref{ref:LIRA},\ref{ref:ESOGarching}}
		\and O.~Lai\inst{\ref{ref:Lagrange}}
		\and R.~Laugier\inst{\ref{ref:KUL}}
		\and J.-B.~Le~Bouquin\inst{\ref{ref:IPAG}}
		\and J.~Leftley\inst{\ref{ref:ESOChile}}
		\and R.~Li\inst{\ref{ref:MPE}}
		\and K.~Li\inst{\ref{ref:Flatiron}}
		\and B.~Lopez\inst{\ref{ref:Lagrange}}
		\and D.~Lutz\inst{\ref{ref:MPE}}
		\and F.~Mannucci\inst{\ref{ref:inafarcetri}}
		\and F.~Mang\inst{\ref{ref:MPE}}
		\and A.~M{\'e}rand\inst{\ref{ref:ESOGarching}}
		\and F.~Millour\inst{\ref{ref:Lagrange}}
		\and M.~Montarg{\`e}s\inst{\ref{ref:LIRA}}
		\and N.~Moruj{\~a}o\inst{\ref{ref:Porto},\ref{ref:CENTRA}}
		\and H.~Nowacki\inst{\ref{ref:Lagrange}}
		\and M.~Nowak\inst{\ref{ref:LIRA}}
		\and S.~Oberti\inst{\ref{ref:ESOGarching}}
		\and J.~Osorno\inst{\ref{ref:LIRA}}
		\and T.~Ott\inst{\ref{ref:MPE}}
		\and C.~Paladini\inst{\ref{ref:ESOChile}}
		\and S.~Pappert\inst{\ref{ref:MPE}}
		\and T.~Paumard\inst{\ref{ref:LIRA}}
		\and K.~Perraut\inst{\ref{ref:IPAG}}
		\and G.~Perrin\inst{\ref{ref:LIRA}}
		\and R.~Petrov\inst{\ref{ref:Lagrange}}
		\and N.~Pourr{\'e}\inst{\ref{ref:IPAG}}
		\and S.~Rabien\inst{\ref{ref:MPE}}
		\and D.C.~Ribeiro\inst{\ref{ref:MPE}}
		\and S.~Robbe-Dubois\inst{\ref{ref:Lagrange}}
		\and M.~Sadun~Bordoni\inst{\ref{ref:MPE}}
		\and J.~Sanchez-Bermudez\inst{\ref{ref:UNAM}}
		\and J.~Sauter\inst{\ref{ref:MPIA}}
		\and M.~Scialpi\inst{\ref{ref:MPE},\ref{ref:UNITN},\ref{ref:UNIFI},\ref{ref:inafarcetri}}
		\and J.~Scigliuto\inst{\ref{ref:Lagrange}}
		\and J.~Shangguan\inst{\ref{ref:kavlichina},\ref{ref:MPE}}
		\and T.~Shimizu\inst{\ref{ref:MPE}}
		\and F.~Soulez\inst{\ref{ref:CRAL}}
		\and C.~Straubmeier\inst{\ref{ref:Cologne}}
		\and E.~Sturm\inst{\ref{ref:MPE}}
		\and M.~Subroweit\inst{\ref{ref:Cologne}}
		\and C.~Sykes\inst{\ref{ref:Southampton}}
		\and L.J.~Tacconi\inst{\ref{ref:MPE}}
		\and P.~Thevenet\inst{\ref{ref:LIRA}}
		\and I.~Urso\inst{\ref{ref:LIRA}}
		\and F.~Vincent\inst{\ref{ref:LIRA}}
		\and J.~Woillez\inst{\ref{ref:ESOGarching}}
		\and G.~Zins\inst{\ref{ref:ESOChile}}
	}
	
	\institute{
		Faculdade de Engenharia, Universidade do Porto, Rua Dr. Roberto Frias, 4200-465 Porto, Portugal
		\label{ref:Porto}
		\and
		CENTRA - Centro de Astrofísica e Gravitação, IST, Universidade de Lisboa, 1049-001 Lisboa, Portugal
		\label{ref:CENTRA}
		\and
		CFisUC, Departamento de F\'isica, Universidade de Coimbra, 3004-516 Coimbra, Portugal 
		\label{ref:Coimbra}
		\and
		LTE, Observatoire de Paris, Universit\'e PSL, Sorbonne Universit\'e, CNRS, 75014 Paris, France
		\label{ref:LTE}
		\and
		European Southern Observatory, Karl-Schwarzschild-Straße 2, 85748 Garching, Germany
		\label{ref:ESOGarching}
		\and
		LIRA, Observatoire de Paris, Université PSL, Sorbonne Université, Université Paris Cité, CY Cergy Paris Université, CNRS, 92195 Meudon, France
		\label{ref:LIRA}
		\and
		Univ. Grenoble Alpes, CNRS, IPAG, 38000 Grenoble, France
		\label{ref:IPAG}
		\and
		The Kavli Institute for Astronomy and Astrophysics, Peking University, Beijing 100871, China
		\label{ref:kavlichina}
		\and
		Max-Planck-Institut für extraterrestrische Physik (MPE), Gie{\ss}enbachstra{\ss}e 1, 85748 Garching, Germany
		\label{ref:MPE}
		\and
		Max-Planck-Institut für Astronomie (MPIA), Königstuhl 17, 69117 Heidelberg, Germany
		\label{ref:MPIA}
		\and
		INAF - Istituto di Astrofisica e Planetologia Spaziali, Via del Fosso del Cavaliere, 00133 Roma, Italy
		\label{ref:inafroma}
		\and
		Institute of Astronomy, KU Leuven, Celestijnenlaan 200D, 3001 Leuven, Belgium
		\label{ref:KUL}
		\and
		Department of Physics, Technical University of Munich, 85748 Garching, Germany
		\label{ref:TUM}
		\and
		School of Physics, University College Dublin, Belfield, Dublin 4, Ireland
		\label{ref:UCD}
		\and
		Departments of Physics and Astronomy, University of California, Berkeley, Berkeley, CA, USA
		\label{ref:Berkeley}
		\and
		European Southern Observatory, Alonso de Córdova 3107, Casilla 19001, Vitacura, Santiago, Chile
		\label{ref:ESOChile}
		\and
		Department of Physics and Astronomy, University of Southampton, Southampton, UK
		\label{ref:Southampton}
		\and
		Department of Astronomy, School of Physics, Peking University, Beijing 100871, People's Republic of China
		\label{ref:unichina}
		\and
		I. Physikalisches Institut, Universität zu Köln, Zülpicher Straße 77, 50937 Cologne, Germany
		\label{ref:Cologne}
		\and
		Université Côte d'Azur, Observatoire de la Côte d'Azur, CNRS, Laboratoire Lagrange, Nice, France
		\label{ref:Lagrange}
		\and
		Center for Computational Astrophysics, Flatiron Institute, 162 Fifth Avenue, New York, NY 10010, USA
		\label{ref:Flatiron}
		\and
		Universidad Nacional Autónoma de México, Instituto de Astronom\'ia, A. P. 702-64, 04510, Ciudad de México, México
		\label{ref:UNAM}
		\and
		University of Trento, Via Sommarive 14, I-38123 Trento, Italy
		\label{ref:UNITN}
		\and
		Università di Firenze, Dipartimento di Fisica e Astronomia,
		via G. Sansone 1, 50019 Sesto Fiorentino (FI), Italy
		\label{ref:UNIFI}
		\and
		INAF - Osservatorio Astrofisico di Arcetri, Largo E. Fermi 5, 50125 Firenze, Italy
		\label{ref:inafarcetri}
		\and
		Univ. Lyon, Univ. Lyon 1, ENS de Lyon, CNRS, Centre de Recherche Astrophysique de Lyon UMR5574, F-69230, Saint Genis-Laval, France
		\label{ref:CRAL}
		\and
		French-Chilean Laboratory for Astronomy, IRL 3386, CNRS and Universidad de Chile, Casilla 36-D, Santiago, Chile
		\label{ref:FCLA}
	}

   \date{}

 
  \abstract
    {		
    	The spin vector of Sgr~A* remains poorly constrained. We formulate an inverse problem to reconstruct it from the three observer-frame spin-dependent secular variations of a single stellar orbit, retaining terms through second post-Newtonian order.
    	The inverse mapping from the observer-frame variations to the spin vector reduces to a single quartic equation for the spin projection onto the orbital angular momentum. In the post-Newtonian regime, this equation admits a simple analytical expression, allowing explicit determination of the spin magnitude and three-dimensional orientation. 
        Combined astrometric and radial velocity measurements enable the full reconstruction of the spin vector. Even without radial velocity measurements, the spin magnitude and inclination can be uniquely recovered, with only a \(\pi\) ambiguity in the spin longitude.
    	For S301, we show that the apsidal and nodal precession and the inclination variation rates probe complementary regions of the spin-orientation parameter space and that, for any non-zero spin, these secular rates cannot vanish simultaneously.
    	These results provide a dynamical route to constraining the spin vector of Sgr~A*.
    }
    

   \maketitle

	\nolinenumbers

\section{Introduction}
At the centre of the Milky Way, at a distance of \(R_0 \sim 8.3\,{\rm kpc}\) \citep{2019A&A...625L..10G,2021A&A...647A..59G}, lies the compact radio source Sagittarius~A* (Sgr~A*) \citep{1974ApJ...194..265B,1975A&A....43..159E,2009ApJ...692.1075G}, associated with a supermassive black hole (SMBH) \citep{2002Natur.419..694S,2008ApJ...689.1044G,2010RvMP...82.3121G,2019A&A...625L..10G}. The region surrounding Sgr~A* hosts a dense stellar population, including a prominent clockwise disc of young stars \citep{2006ApJ...643.1011P,2009ApJ...697.1741B}.

The orientation of this stellar disc provides a reference against which the spin axis of Sgr~A* can be compared, potentially offering insights into the black hole's growth history. In particular, an alignment between the black hole's spin axis and the angular momentum of the stellar disc could favour a history dominated by coherent accretion, whereas a significant misalignment could instead suggest a more chaotic accretion history \citep{2016ApJ...827..114Y}. Additionally, comparing the spin orientation of Sgr~A* with the direction of any associated jet emission could help determine whether the jet orientation is primarily governed by the black hole's spin or by the angular momentum of the accretion flow \citep{2023MNRAS.521.4277R}. The spin orientation of Sgr~A* could provide complementary insights into both its growth history and the dynamics of its present-day accretion flow.

Published constraints on the spin of Sgr~A* span a broad range, reflecting their dependence on different observational probes and modelling assumptions \citep[e.g.][]{2020ApJ...901L..32F,2022ApJ...932L..17F,2022ApJ...930L..12E,2023Astro...2..141D,2024MNRAS.527..428D,2025A&A...698A..62J}. \citet{2024NatAs...8.1592W} argued that the spin properties inferred from Event Horizon Telescope observations are difficult to reconcile with accretion-only growth scenarios and showed that a past SMBH merger could reproduce the inferred properties. These results emphasise the importance of obtaining constraints on both the magnitude and orientation of the spin of Sgr~A*.

The black hole spin induces secular orbital precessions through the Lense--Thirring effect \citep{1918PhyZ...19..156L}, and dynamical probes such as binary pulsars \citep{1999ApJ...514..388W} and S-stars \citep{2008ApJ...674L..25W,2010PhRvD..81f2002M,2024MNRAS.534.1329T} have been proposed as means of measuring these effects. 
Previously known S-stars have comparatively large pericentre distances that make the frame-dragging signal difficult to detect. Detecting such effects on observationally accessible timescales requires an orbit with a smaller pericentre distance than that of S2 \citep{2017A&A...608A..60G,2018MNRAS.476.3600W,2023MNRAS.522.5828C}. The recent discovery of S301 \citep{2026Natur.657..359A}, with a pericentre distance an order of magnitude smaller than that of S2, provides a more favourable opportunity to probe the spin of Sgr~A*.

The observer-frame secular variations of the argument of pericentre, longitude of the ascending node, and inclination have been derived in the literature, first without the 2PN Schwarzschild contribution by \citet{2008ApJ...674L..25W} and more recently with this term included by \citet{2026A&A...707A.207A}. These studies establish the forward mapping from the spin parameters of Sgr~A* to the corresponding secular shifts. Detectability alone does not establish identifiability. This raises a distinct question: within the adopted 2PN model, do the three spin-dependent secular shifts uniquely determine the spin vector of Sgr~A*?

This work is organised as follows. In Sect.~\ref{sec:observational_constraints}, we derive the observer-frame secular variations with a Hamiltonian approach. We then introduce a Keplerian secular model and use mock data in a Fisher information matrix analysis to estimate the uncertainties expected for GRAVITY+ and MICADO. In Sect.~\ref{sec:spin_reconstruction}, we look at how the variations depend on orientation, how detectable they are, and where their blind spots lie. Inverting the three observables reduces the spin reconstruction to a quartic equation for the spin's projection onto the orbital angular momentum, which a simpler relation approximates well. 
This allows us to reconstruct the full black hole spin vector from combined astrometric and radial velocity measurements. We further show that astrometry alone is sufficient to recover its magnitude and inclination.

We check these results with Monte Carlo simulations that include correlated noise. Sect.~\ref{sec:conclusions} summarises our findings.

\section{Observational constraints}\label{sec:observational_constraints}
\subsection{Secular variations in the observer's frame}\label{sec:observer_frame}
\begin{figure}[!h]
	\centering
	\includegraphics[width=\columnwidth]{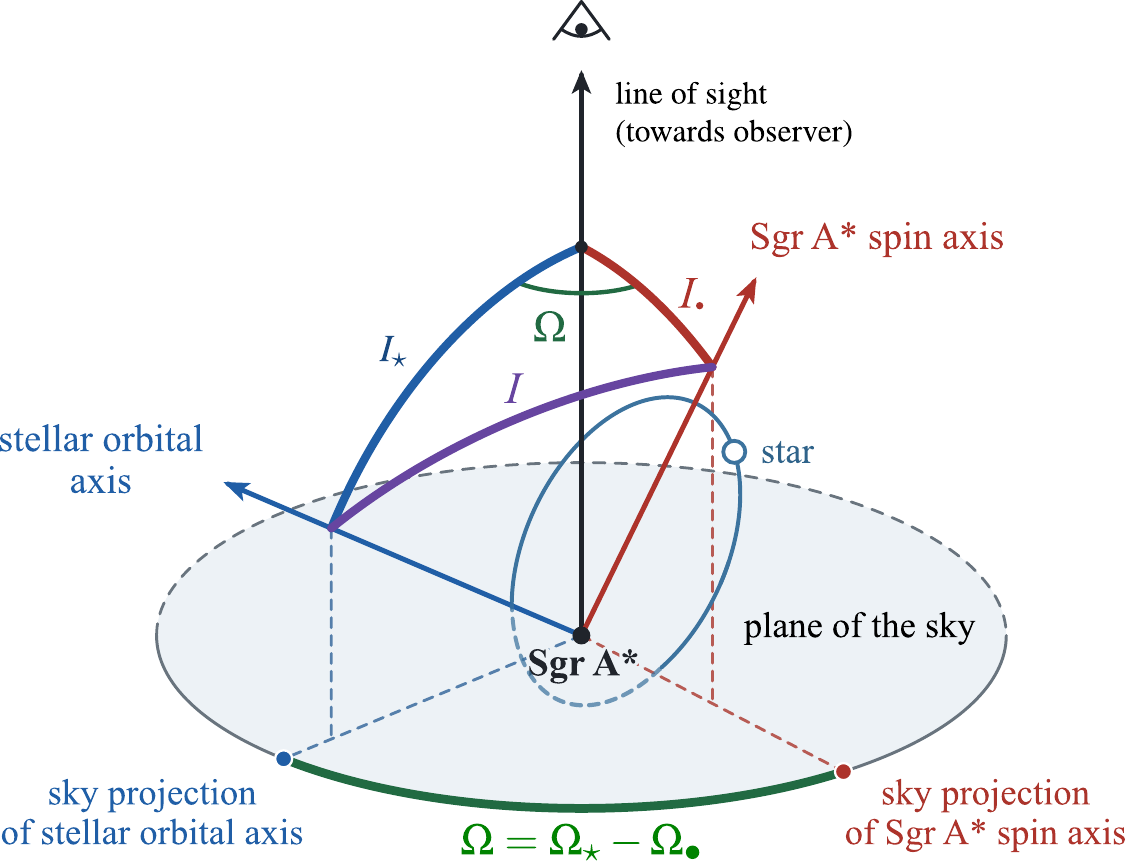}
	\caption{
		Schematic representation of the relevant angles associated with Sgr A* and the star in the observer's frame. The red and blue angles, \(I_\bullet\) and \(I_\star\), denote the inclinations of the Sgr A* spin axis and the stellar orbital angular momentum axis, respectively, with respect to the line of sight. The purple angle, \(I\), represents the mutual inclination between the Sgr A* spin axis and the stellar orbital angular momentum vector. Finally, the green angle, \(\Omega\), denotes the angle between their respective projections onto the plane of the sky.
	}
	\label{fig:sky_frame_angle}
\end{figure}

In Fig.~\ref{fig:sky_frame_angle}, we show a schematic representation of a star orbiting Sgr A*. In this figure, we define the line of sight, which corresponds to the direction along which observations are made and is normal to the plane of the sky, with respect to which the orientation of the orbit is defined. However, there is another plane in which precessions are commonly computed in the literature: the ``equatorial'' plane of the black hole \citep[e.g.][]{2013degn.book.....M}. The secular variations obtained in the ``equatorial'' plane cannot be directly inferred from observations since they are defined in a different plane. The connection between the sky plane and the black hole ``equatorial'' plane is illustrated in Fig.~\ref{fig:sky_frame_angle}. Using spherical trigonometry, we can transform from one plane to the other \citep[e.g.][]{2012A&A...541A.151G,2015A&A...582A..69C}
\begin{align}
	\cos I
	&=
	\cos I_\star\cos I_\bullet
	+
	\sin I_\star\sin I_\bullet
	\cos\Omega,
	\\
	\Omega
	&=
	\Omega_\star-\Omega_\bullet,
\end{align}
where \(I_\star\) and \(I_\bullet\) are the inclination angles of the stellar orbital angular momentum and the black hole spin axis with respect to the line of sight, respectively, and \(\Omega_\star\) and \(\Omega_\bullet\) are the longitudes of the ascending nodes of the stellar orbital plane and the black hole equatorial plane measured in the plane of the sky, respectively. Also, \(I\) denotes the mutual inclination between the stellar orbital angular momentum and the black hole spin axis, and \(\Omega\) is the difference between their node longitudes.

To compute the secular evolution of the orbital elements in the observer's frame, we apply the Lie-series approach of \citet{2026arXiv261007123S} (see Appendix~\ref{app:obser_frame_prec} for further details).

The apsidal precession rate in the observer's frame can be written as
\begin{align}
	\dot\omega_\star
	&=
	\dot\omega_{\rm S} + \dot\omega_{J},
	\label{eq:dot_omega_full}
\end{align}
where
\begin{align}
	\dot\omega_{\rm S}
	&=
	\frac{3n\mu}{ac^2(1-e^2)}
	+
	\frac{15n\mu^2(6+e^2)}
	{4a^2c^4(1-e^2)^2}, 
\end{align}
is the Schwarzschild contribution and
\begin{align}
	\dot\omega_{J}
	\label{eq:dot_omega}
	&=
	-2\nu\cos I
	-\frac{3}{4}n\chi^2\eta^2
	\left(1+\cos^2 I\right)
	-\dot\Omega_\star \cos I_\star, 
\end{align}	
is the spin contribution, with
\begin{align}
	\nu
	&=
	n \left(
	2\chi\eta^{3/2}
	-
	\frac{3}{2}\chi^2\eta^2\cos I
	\right), \\
	n
	&=
	\frac{2\pi}{P}, \\
	\eta
	&=
	\frac{\mu}{ac^2(1-e^2)}.
\end{align}
Here, \(c\) is the speed of light, \(\mu=\mathcal{G}M_\bullet\), where \(\mathcal{G}\) is the gravitational constant and \(M_\bullet\) is the mass of Sgr A*. The quantity \(\chi\) denotes its dimensionless spin parameter,\footnote{The dimensionless spin parameter is related to the spin angular momentum \(J_\bullet\) through \(J_\bullet = \chi\mu^2/(c\mathcal{G})\).} while \(P\), \(a\), and \(e\) denote the orbital period, the semi-major axis, and the eccentricity of the star under consideration, respectively.
We adopt orbital elements associated with Delaunay actions (Eq.~\eqref{eq:delaunay_variables}). The coefficient of the 2PN Schwarzschild term may vary depending on the convention used for the orbital parameters \citep{2019CQGra..36k5001T}.

The nodal precession and inclination shift rates in the observer's frame can be written as
\begin{align}
	\dot\Omega_\star
	&=
	\nu
	\left(
	\cos I_\bullet
	-
	\cot I_\star
	\sin I_\bullet
	\cos\Omega
	\right),
	\label{eq:dot_Omega}
	\\
	\dot I_\star
	&=
	-\nu
	\sin I_\bullet
	\sin\Omega.
	\label{eq:dot_I}
\end{align}

Equations~\eqref{eq:dot_omega_full}, \eqref{eq:dot_Omega} and \eqref{eq:dot_I} reproduce the observer-frame secular rates derived by \citet{2008ApJ...674L..25W} and \citet{2026A&A...707A.207A}, although they are obtained here within a different framework.

Then, we may express the spin-dependent secular variations in terms of the number of elapsed orbits, \(N\)
\begin{align}
	\frac{\Delta\omega_{J}}{N}
	&=
	-2\Delta\Phi\cos I_0
	-\frac{3\pi}{2}\chi^2\eta^2(1+\cos^2 I_0)
	-\frac{\Delta\Omega_\star}{N}\cos I_{\star,0}, \label{eq:secular_omega}\\
	\frac{\Delta\Omega_\star}{N}
	&=
	\Delta\Phi\left(
	\cos I_\bullet-\cot I_{\star,0}\sin I_\bullet\cos\Omega_0
	\right), \label{eq:secular_Omega}\\
	\frac{\Delta I_\star}{N}
	&=
	-\Delta\Phi\sin I_\bullet\sin\Omega_0, \label{eq:secular_I}
\end{align}
where the subscript \(0\) denotes quantities evaluated at the reference epoch \(t_0\), and
\begin{align}
	\cos I_0
	&=
	\cos I_{\star,0}\cos I_\bullet
	+
	\sin I_{\star,0}\sin I_\bullet\cos\Omega_0,\\
	\Omega_0 &= \Omega_{\star,0}-\Omega_\bullet,\\
	\Delta \omega_{J}
	&= \omega_{J}(N)-\omega_{J}(0),\\
	\Delta\Omega_{\star} &= \Omega_\star(N)-\Omega_\star(0),\\
	\Delta I_{\star} &= I_\star(N)-I_\star(0),\\
	\Delta\Phi
	&=
	\frac{2\pi}{n}\nu_0
	=
	4\pi\chi\eta^{3/2}
	-
	3\pi\chi^2\eta^2\cos I_0.
\end{align}

\subsection{Observability}\label{sec:observability}
To assess the observability of the spin-induced secular variations, we estimate their uncertainties from astrometric and radial velocity (RV) measurements using a Fisher information matrix. Assuming independent Gaussian measurement uncertainties, the Fisher information matrix is given by \citep[e.g.][]{2019ApJ...880...87H, 2026arXiv261037757A}
\begin{equation}
	\begin{aligned}
		F_{ij} ={}&
		\sum_{k=1}^{N_{\rm ast}}
		\frac{1}{\sigma_{{\rm ast},k}^{2}}
		\left(
		\frac{\partial x_k}{\partial \theta_i}
		\frac{\partial x_k}{\partial \theta_j}
		+
		\frac{\partial y_k}{\partial \theta_i}
		\frac{\partial y_k}{\partial \theta_j}
		\right)\\
		&+
		\sum_{k=1}^{N_{\rm RV}}
		\frac{1}{\sigma_{{\rm RV},k}^{2}}
		\frac{\partial \dot{z}_k}{\partial \theta_i}
		\frac{\partial \dot{z}_k}{\partial \theta_j},
	\end{aligned}
\end{equation}
where \(x_k\) and \(y_k\) denote the model-predicted sky-plane projected positions, and \(\dot{z}_k\) is the model-predicted line-of-sight projected velocity at the corresponding observation epochs (see Eq.~\eqref{eq:secular_model}). The parameter vector is defined as
\begin{equation}
	\boldsymbol{\theta} =
	(\dot\omega_{J},\dot\Omega_\star,
	\dot{I}_\star).
\end{equation}
The quantities \(\sigma_{{\rm ast},k}\) and \(\sigma_{{\rm RV},k}\) denote the astrometric and RV uncertainties, respectively, while \(N_{\rm ast}\) and \(N_{\rm RV}\) denote the corresponding numbers of observations.

In this analysis, the orbital parameters and other system parameters, such as the black-hole mass and the distance to Sgr A*, are held fixed at their fiducial values \citep[cf.][]{2026Natur.657..359A}. We focus exclusively on estimating the uncertainties in the three spin-dependent secular variations (Eqs.~\eqref{eq:secular_omega}--\eqref{eq:secular_I}). These uncertainties are obtained from the corresponding diagonal elements of the covariance matrix
\begin{equation}
	\sigma_{\theta_i}=\sqrt{\left(F^{-1}\right)_{ii}},
\end{equation}
which account for correlations between the three quantities. 

We model the orbit as an instantaneous osculating Keplerian orbit, which allows us to express the sky-plane positions and the 
line-of-sight velocity as follows \citep[e.g.,][]{1978bah..book.....R, 2010exop.book...15M}:
\begin{equation}
	\begin{aligned}
		x &= \frac{r}{R_0}
		\left(
		\cos\Omega_\star\cos u
		-\sin\Omega_\star\sin u\cos I_\star
		\right),\\
		y &= \frac{r}{R_0}
		\left(
		\sin\Omega_\star\cos u
		+\cos\Omega_\star\sin u\cos I_\star
		\right),\\
		\dot{z} &= v_0\left(\cos(\omega_\star+f)+e\cos\omega_\star\right)\sin I_\star,
	\end{aligned}
	\label{eq:secular_model}
\end{equation}
where \(u=f+\omega_\star\), \(f\) is the true anomaly, \(v_0=n a/\sqrt{1-e^2}\), and \(r=a(1-e^2)/(1+e\cos f)\) is the orbital radius.

For the Fisher analysis, we approximate the secular evolution of the orbital elements by assuming constant variation rates (Eqs.~\eqref{eq:dot_omega_full}, \eqref{eq:dot_Omega} and \eqref{eq:dot_I}) over the observational baseline,
\begin{equation}
	\begin{aligned}
		\omega_\star(t)
		&=\omega_{\star,0}
		+\dot{\omega}_\star \left(t - t_0\right),\\
		\Omega_\star(t)
		&=\Omega_{\star,0}
		+\dot{\Omega}_\star \left(t - t_0\right),\\
		I_\star(t)
		&=I_{\star,0}
		+\dot{I}_\star \left(t - t_0\right),
	\end{aligned}
\end{equation}
where \(t\) is the time elapsed since the reference epoch \(t_0\).

The Fisher analysis illustrates the sensitivity of astrometry and radial velocities to the three secular variations with the orbital and system parameters fixed at their fiducial values. Estimating the precision attainable from observations would require fitting the orbital parameters, system parameters, and secular precessions jointly. A more thorough treatment is beyond the scope of this work, but could be incorporated into a more comprehensive analysis using the model developed by \citet{AbdElDayem2026}.

\subsection{Mock data}~\label{sec:mock_data}
In this work, we adopt the second of the two orbital solutions for S301 reported by \citet{2026Natur.657..359A}, which predicts the weaker Lense--Thirring signal. 
Following the same study, we assume astrometric precisions of \(100\,\mu\mathrm{as}\) for GRAVITY+ and \(50\,\mu\mathrm{as}\) for MICADO. For the RV measurements, we adopt an uncertainty of \(1\,\mathrm{km\,s^{-1}}\), as forecast for MICADO \citep{2021Msngr.182...17D}. 
We further assume uniform temporal sampling, with 100 observations evenly distributed over each orbit. This corresponds to 100 astrometric observations with each of GRAVITY+ and MICADO, together with 100 RV measurements with MICADO per orbit. 
We consider two observing baselines, corresponding to one and five complete orbital periods of S301.

For each observing scenario, we estimate the uncertainties in the three spin-induced variations by constructing the Fisher information matrix from the combined astrometric and RV measurements. The resulting uncertainties are summarised in Table~\ref{tab:fisher_matrix_uncertainties}.
\begin{table}[H]
	\caption{Fisher-matrix uncertainties in the spin-induced secular variations of S301 for observing baselines of 1 and 5 complete orbits.}
	\label{tab:fisher_matrix_uncertainties}
	\centering
	\begin{tabular}{lccc}
		\hline\hline
		Observing baseline
		& \(\sigma\left(\Dot\omega_{J}\right)\)
		& \(\sigma\left(\Dot\Omega_\star\right)\)
		& \(\sigma\left(\Dot{I}_\star\right)\) \\
		& (deg/yr) & (deg/yr) & (deg/yr) 
		\\
		\hline	
		1 orbit  & 0.0025  & 0.0046  & 0.0018  \\
		5 orbits & 0.00018 & 0.00033 & 0.00017 \\
		\hline
	\end{tabular}
	\tablefoot{
		Each observing campaign combines astrometric measurements from GRAVITY+ and MICADO with radial-velocity monitoring using MICADO. The quoted uncertainties are conditional on the adopted fiducial orbital and system parameters and do not account for correlations with their uncertainties, which should be considered in a full orbital fit.
	}
\end{table}

\section{Spin reconstruction}\label{sec:spin_reconstruction}
\subsection{Spin-orientation complementarity and the absence of blind spots}\label{sec:compl_blind_spots}
\begin{figure}[!h]
	\centering
	\includegraphics[width=\columnwidth]{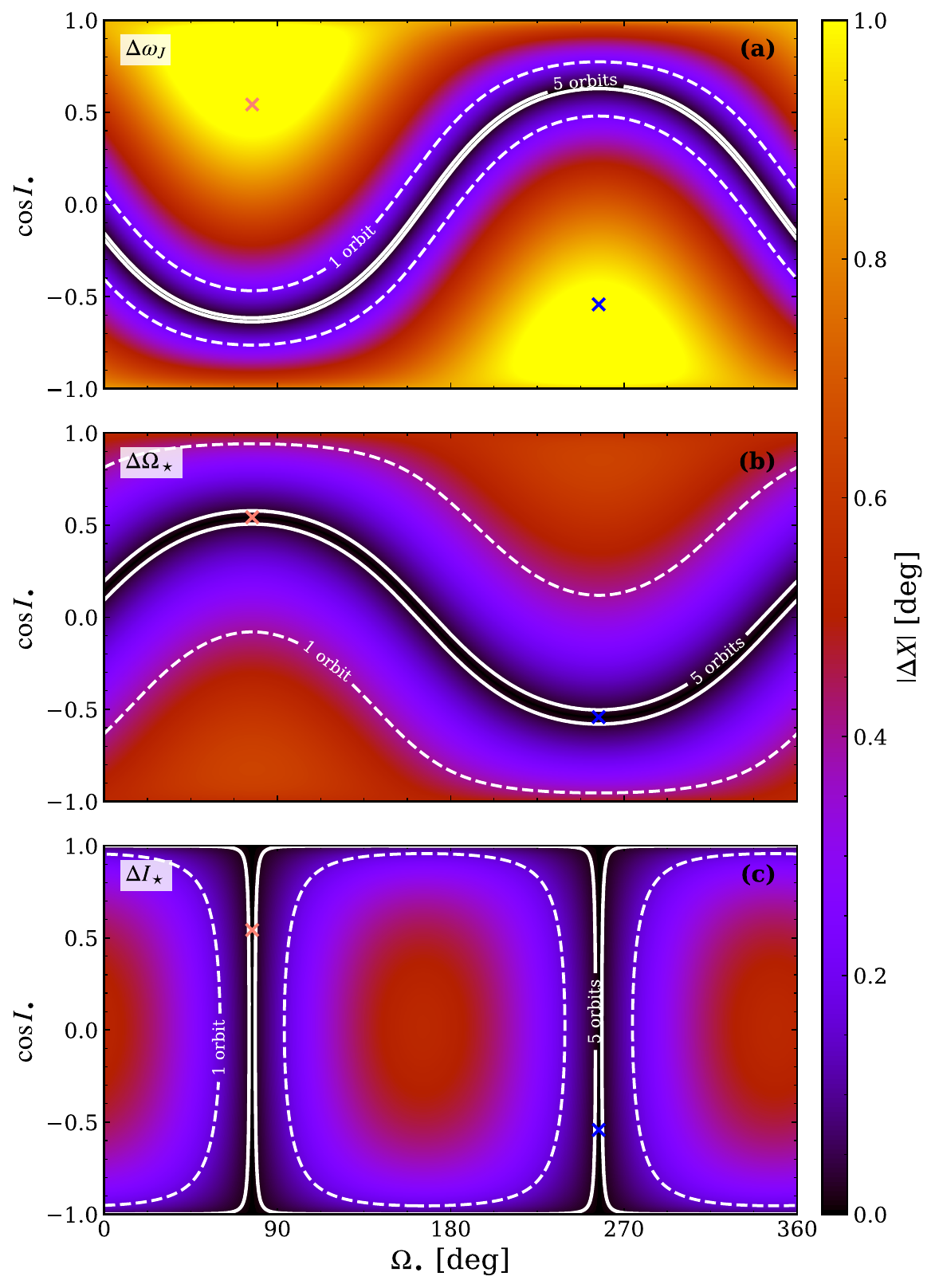}
	\caption{
		Spin-orientation space in \((\Omega_\bullet,\cos I_\bullet)\) for \(\chi=1\), coloured by the absolute values of the spin-induced apsidal precession in panel (a), nodal precession in panel (b), and inclination shift in panel (c). 
		The colour scale shows the absolute variations accumulated over ten orbits. 
		The dashed and solid contours mark where the absolute shift per orbit equals its conditional Fisher uncertainty for observing baselines of one and five orbits, respectively. 
		The blue and salmon crosses denote the aligned and anti-aligned spin-vector configurations, respectively.
	}
	\label{fig:precession_chi1_three_observables}
\end{figure}

In Fig.~\ref{fig:precession_chi1_three_observables}, we show the apsidal and nodal precessions, and the inclination shift accumulated over 10 orbits in the \((\Omega_\bullet,\cos I_\bullet)\) plane. Varying \(\chi\) changes the relative strengths of the spin-orbit and spin-induced quadrupole contributions. Here, we fix \(\chi=1\) to isolate the dependence on \((\Omega_\bullet,\cos I_\bullet)\). 
\label{sec:spin_observables_parameter_constraint}
Figure~\ref{fig:precession_chi1_three_observables}(a) shows that the apsidal precession is largest near the aligned and anti-aligned configurations, but becomes strongly suppressed for some intermediate spin orientations. In these regions, the nodal precession provides a complementary constraint, although its amplitude is generally smaller. Some orientations nevertheless suppress both precessions. The inclination shift is particularly informative in these regions, with its magnitude exceeding the conditional Fisher uncertainty for the one-orbit case for some spin orientations. This complementarity has a geometrical origin: inclination shift probes the component of the black hole spin that lies in the plane of the sky and is perpendicular to the projected orbital angular momentum vector. It can therefore remain appreciable even when the apsidal and nodal precessions are suppressed.

Considering the frame-invariant combination of the orbital-plane precessions \citep{2020ApJ...888L...8N, 2023ApJ...959...58W},
\begin{equation}
	\nu_{\perp}
	\equiv
	\left((\dot{I}_\star)^2
	+
	(\dot\Omega_\star\sin I_\star)^2
	\right)^{1/2}
	=
	\nu\sin I,
	\label{eq:frame_invariant_R}
\end{equation}
we see that, for a non-zero black hole spin, \(\nu\neq 0\), this quantity vanishes only when \(\sin I=0\), corresponding to the black hole spin being either aligned or anti-aligned with the orbital angular momentum. In these configurations, the orbital-plane precessions vanish, leaving \(\chi\) as the only unknown parameter.

On the other hand, following \citet{2020ApJ...888L...8N} and \citet{2023ApJ...959...58W}, we introduce a second frame-invariant combination that remains sensitive to the spin in these limiting configurations
\begin{equation}
	\dot{\psi}
	\equiv
	\dot\omega_{J}
	+\dot\Omega_\star\cos I_\star,
	\label{eq:frame_invariant_psi}
\end{equation}
which reduces to
\begin{equation}
	\dot\psi=
	\begin{cases}
		n\,\chi\eta^{3/2}
		\left(-4+\frac{3}{2}\chi\sqrt{\eta}\right), & I=0,\\[1ex]
		n\,\chi\eta^{3/2}
		\left(4+\frac{3}{2}\chi\sqrt{\eta}\right), & I=\pi.
	\end{cases}
\end{equation}
Hence, we may conclude that, for a non-zero black hole spin, there is no spin orientation for which all three spin-dependent secular variations vanish simultaneously.
\begin{figure*}[t]
	\centering
	\includegraphics[width=\textwidth]{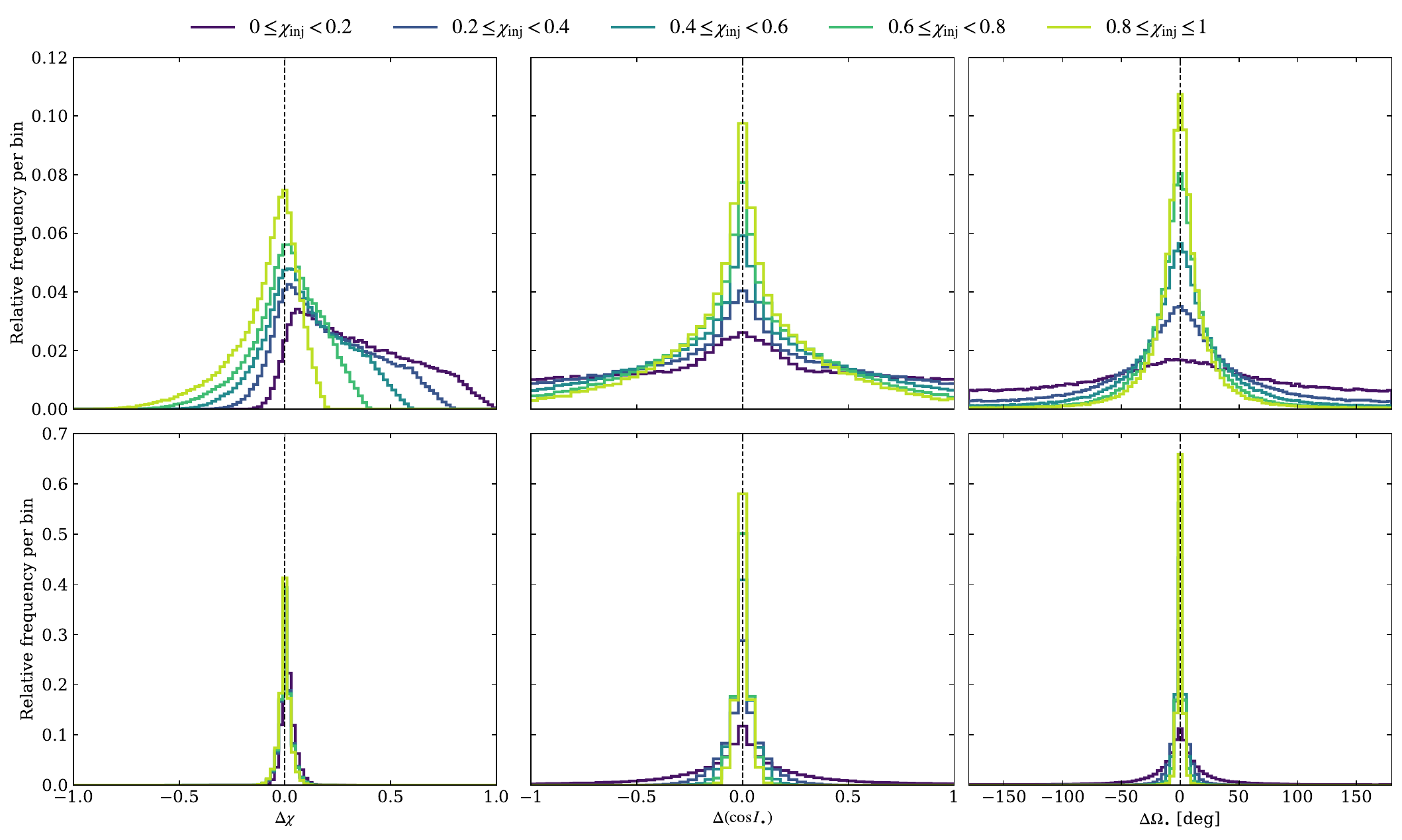}
	\caption{
		The top panels show the relative frequencies of the differences between the recovered and injected values of \(\chi\) (left panel), \(\cos I_\bullet\) (middle panel), and \(\Omega_\bullet\) (right panel) for the one-orbit case. The bottom panels show the corresponding relative frequencies for the five-orbit case.
		In both cases, we account for the Fisher information matrix uncertainties associated with each observer-frame measurement for the corresponding observing baselines (Table~\ref{tab:fisher_matrix_uncertainties}).
		The dashed line in each panel represents the ideal recovery, i.e., assuming measurements without uncertainties.
	}
	\label{fig:inversion_validity}
\end{figure*}

\subsection{Analytical inversion of the spin vector}\label{sec:spin_inversion}
We now show how the black hole spin vector can be reconstructed from the three sky-frame observables: \(\dot\omega_{J}\), \(\dot\Omega_\star\), and \(\dot I_\star\) (Eqs.~\eqref{eq:dot_omega}, \eqref{eq:dot_Omega}, \eqref{eq:dot_I}). These equations form a nonlinear system for the magnitude and orientation of the black hole spin. Introducing the spin projection \(\bar\chi\equiv\chi\cos I\) and using the frame-invariant combinations \(\nu_{\perp}\) and \(\dot\psi\), defined in Eqs.~\eqref{eq:frame_invariant_R} and \eqref{eq:frame_invariant_psi}, respectively, we obtain the following equation for \(\bar\chi\)
\begin{equation}
	\left(
	\frac{\dot\psi}{n}
	+4\eta^{3/2}\bar\chi
	-\frac{3}{2}\eta^2\bar\chi^2
	\right)
	\left(
	2\eta^{3/2}
	-\frac{3}{2}\eta^2\bar\chi
	\right)^2
	+\frac{3}{4}\eta^2\left(\frac{\nu_{\perp}}{n}\right)^2
	=
	0.
	\label{eq:invert_p_quartic}
\end{equation}
In the post-Newtonian regime, that is, for \(\eta \ll 1\), we may write 
\begin{equation}
	\bar\chi
	=
	-\frac{1}{4n\,\eta^{3/2}}
	\left(
	\dot\psi
	-\frac{3}{32n\,\eta}
	\left(\dot\psi^2-2\nu_{\perp}^2\right)
	\right)
	+\mathcal O(\eta).
	\label{eq:invert_p_quartic_linear}
\end{equation}
The quantities \(\nu_{\perp}\) and \(\dot\psi\) can, in principle, be inferred from observations of the orbit of S301; then, using Eq.~\eqref{eq:invert_p_quartic_linear}, we may estimate \(\bar\chi\).	

Once \(\bar\chi\) is determined, the dimensionless spin magnitude follows from
\begin{equation}
	\chi
	=
	\left(
	\bar\chi^2
	+
	\left(\frac{
		\,\nu_{\perp}/n
	}{
	2\eta^{3/2}-\frac{3}{2}\eta^2\bar\chi
	}
	\right)^2
	\right)^{1/2},
	\label{eq:invert_chi_quadratic}
\end{equation}
the inclination of the black hole spin axis is
\begin{equation}
	\cos I_\bullet
	=
	\frac{1}{\chi}
	\Biggl(
	\bar\chi\cos I_\star
	+
	\frac{
		\,\dot\Omega_\star\sin^2 I_\star / n
	}{2\eta^{3/2}
	  -\frac{3}{2}\eta^2\bar\chi
	}
	\Biggr),
	\label{eq:invert_cos_I_bullet_quadratic}
\end{equation}
and the longitude of the black hole spin is \(\Omega_\bullet = \Omega_\star - \Omega\), with
\begin{equation}
	\begin{aligned}
		\sin\Omega
		&= -\frac{\dot I_\star/n}{
			\chi\sin I_\bullet
			\left(
			2\eta^{3/2}
			- \frac{3}{2}\eta^2\bar\chi
			\right)
		},\\
		\cos\Omega
		&= \frac{\sin I_\star}{\chi\sin I_\bullet}
		\left(
		\bar\chi
		- \frac{\dot\Omega_\star\cos I_\star/n}{
			2\eta^{3/2}
			- \frac{3}{2}\eta^2\bar\chi
		}
		\right).
	\end{aligned}
	\label{eq:invert_Omega_bullet_quadratic}
\end{equation}
Equations~\eqref{eq:invert_chi_quadratic}--\eqref{eq:invert_Omega_bullet_quadratic} allow us to uniquely reconstruct the black hole spin vector from the three rates: \(\dot\omega_{J}\), \(\dot\Omega_\star\), and \(\dot I_\star\).

It is worth noting that the reconstructed spin magnitude and inclination are invariant under orbital reflection (see Appendix~\ref{app:reflection_invariance} for details). Our method can be applied without breaking the degeneracy between mirror-image orbital solutions to recover the black hole spin magnitude and inclination. However, radial velocity measurements are still required to uniquely determine the spin longitude and, consequently, the full spin vector.

The spin reconstruction may be affected by Newtonian perturbations contributing to the observed precession of S301. However, these perturbations are predominantly sensitive to the orbital motion near apocentre \citep{2022A&A...660A..13H, 2025A&A...701A..89S}, whereas spin-induced effects are strongest near pericentre \citep{2026Natur.657..359A}. Combining observations of S301 with those of stars having larger pericentres but comparable apocentres could help constrain the Newtonian contribution \citep{2026arXiv260724931P}. Subtracting this contribution from the inferred precession of S301 would allow us to isolate the relativistic precession and, in particular, its spin-induced component, enabling us to reconstruct the spin vector.

\subsection{Numerical validation of the inverse mapping}\label{sec:num_validation}
To assess the numerical consistency of the inversion relations in Eqs.~\eqref{eq:invert_chi_quadratic}--\eqref{eq:invert_Omega_bullet_quadratic},
we perform a Monte Carlo simulation in which we generate \(10^6\) sets of \((\chi,\cos I_\bullet,\Omega_\bullet)\) by uniformly sampling each parameter over its physical range. For each injected spin configuration, we compute the apsidal and nodal precessions and the inclination shift in the observer's frame. 
We then add correlated zero-mean Gaussian noise using the full conditional covariance matrices obtained from the Fisher analysis in Sect.~\ref{sec:observability} for observing baselines of 1 and 5 orbits.
We use Eq.~\eqref{eq:invert_p_quartic} to determine \(\bar\chi\), and then apply the inversion relations in Eqs.~\eqref{eq:invert_chi_quadratic}--\eqref{eq:invert_Omega_bullet_quadratic} to assess whether the injected parameters can be recovered in the 1- and 5-orbit cases.

In Fig.~\ref{fig:inversion_validity}, we show the relative frequency of the deviations between the recovered and injected values of \(\chi\), \(\cos I_\bullet\), and \(\Omega_\bullet\), using 1 orbit (top panels) and 5 orbits (bottom panels).
For the 1-orbit case, we see that the recovered values are widely scattered across the domain of each parameter.
When we consider 5 orbits, we see that the residual distributions remain approximately centred on zero but become narrower as the level of Gaussian noise decreases.
In this sense, we may say that the accuracy of the analytical inversion depends on the observational uncertainties. 
In both cases, we also consider the ideal scenario in which the precessions are measured perfectly, without uncertainties (dashed line in each panel), and find that the recovery is highly accurate, up to numerical precision.
These results support the numerical consistency of the analytical inversion under the adopted noise model.

We applied the same method using Eq.~\eqref{eq:invert_p_quartic_linear} to determine \(\bar\chi\), instead of Eq.~\eqref{eq:invert_p_quartic}. We found that the overall recovery was similar, but using Eq.~\eqref{eq:invert_p_quartic_linear} reduced the runtime by approximately a factor of 20.

We note that the spherical parametrisation becomes coordinate-singular when \(\sin I_\bullet=0\) or \(\sin I_\star=0\), since the corresponding sky-projected position angles become undefined. Therefore, the inversion relations expressed in terms of spherical angles are valid only away from these limiting cases.

\section{Conclusions}\label{sec:conclusions}
Using S301 as an illustrative application, we have shown that the apsidal and nodal precessions and inclination variation in the observer's frame probe complementary projections of the black hole spin vector. Consequently, configurations in which one or two variations are weak may still be accessible through the remaining variations. We have demonstrated that, for a non-zero spin, all three spin-dependent secular variations cannot vanish simultaneously, regardless of the spin orientation.

We have solved the inverse problem of reconstructing the spin vector of Sgr~A* from the three spin-dependent orbital variations in the observer frame, computed up to 2PN order. We have shown that this non-linear problem reduces to a single quartic equation for the projection of the dimensionless spin vector onto the orbital angular momentum direction. In the post-Newtonian regime, this projection admits a simple analytical expression. We derive explicit expressions for the spin magnitude and its three-dimensional orientation. These expressions can be evaluated once the spin projection has been determined, allowing the full black hole spin vector to be reconstructed.
The reconstruction is unique when both astrometry and radial velocity measurements are available. Moreover, even without radial velocity measurements, the spin magnitude and inclination relative to the line of sight can still be uniquely determined, leaving only a twofold ambiguity in the spin longitude.

Once the apsidal and nodal precession and inclination variation become accessible, the framework developed here will enable the reconstruction of the full three-dimensional spin vector of Sgr~A*, providing new insights into the spin history of the Galactic Centre black hole.

\begin{acknowledgements}
	We are very grateful to our funding agencies (MPG, ERC, CNRS [PNCG, PNGRAM], DFG, BMBF, Paris Observatory [CS, PhyFOG], Observatoire des Sciences de l'Univers de Grenoble, and the Funda\c c\~ao para a Ci\^encia e a Tecnologia), to ESO and the Paranal staff, and to the many scientific and technical staff members in our institutions, who helped to make NACO, SINFONI, and GRAVITY a reality. 
	C.C., N.A., N.M., P.G., and R.P.S. acknowledge financial support from national funds provided by FCT – Fundação para a Ciência e a Tecnologia, I.P., Portugal, through funding awarded to the Center for Astrophysics and Gravitation (CENTRA/IST/ULisboa) under grants No. UID/PRR/00099/2025 (\href{https://doi.org/10.54499/UID/PRR/00099/2025}{10.54499/UID/PRR/00099/2025}) and No. UID/00099/2025 (\href{https://doi.org/10.54499/UID/00099/2025}{10.54499/UID/00099/2025}).
	A.C.M.C. and R.P.S. acknowledge financial support from national funds provided by FCT – Fundação para a Ciência e a Tecnologia, I.P., Portugal, through funding awarded to CFisUC under grant No. UID/04564/2025 (\href{https://doi.org/10.54499/UID/04564/2025}{10.54499/UID/04564/2025}).
	R.P.S. acknowledges financial support provided by FCT – Fundação para a Ciência e a Tecnologia, I.P., Portugal, under project 2024.01252.BD (\href{https://doi.org/10.54499/2024.01252.BD}{10.54499/2024.01252.BD}).
	This work was supported by Paris Île-de-France Region, the French National Research Agency (ANR) under grant ANR-23-EDIR-0003 (GRAFITY), the "Action Thématique Gravitation Références Astronomie Métrologie" (ATGRAM), the "Action Thématique Phénomènes Extrêmes et Multimessagers" (ATPEM), and the "Action Thématique Cosmologie et Galaxies" (ATCG), of
	CNRS/INSU, with co-funding by CNRS/IN2P3, CNRS/INP, CEA and CNES. J.S. acknowledges the National Science Foundation of China (12233001) and the National Key R\&D Program of China (2022YFF0503401). 
	J.S-B. acknowledges the support received from the UNAM DGAPA-PAPIIT project AG-101025 and from the SECIHTI Ciencia de Frontera project CBF-2025-I-3033. 
\end{acknowledgements}

\bibliographystyle{aa} 
\bibliography{aa} 

\begin{appendix}
\section{Derivation of the observer-frame secular variations}\label{app:obser_frame_prec}
Following the secular post-Newtonian Hamiltonian framework of \citet{2026arXiv261007123S}, we expand the Kerr Hamiltonian to include 2PN terms
\begin{align}
	\langle\mathcal H^\prime\rangle
	=
	{}&
	\mathcal H_0
	+\langle\epsilon^2\mathcal H_1\rangle
	+\langle\epsilon^3\mathcal H_{1.5}\rangle 
	+\langle\epsilon^4\mathcal H_{2,\mathrm{sec}}\rangle,
	\\
	\langle\epsilon^4\mathcal H_{2,\mathrm{sec}}\rangle
	&\equiv
	\langle\epsilon^4\mathcal H_2\rangle
	+
	\frac{1}{2}
	\left\langle
	\epsilon^4
	\{\widetilde{\mathcal H}_1,S_1\}
	\right\rangle .
	\label{eq:sm_kerr_secular_hamiltonian}
\end{align}
Here, we introduce a formal dimensionless expansion parameter \(\epsilon\sim v/c\), where \(\{\cdot,\cdot\}\) denotes the Poisson bracket, \(S_1\) is the first-order generating function of the canonical transformation, and \(\widetilde{\mathcal H}_1\) denotes the oscillatory part of the first-order perturbation, defined as
\begin{equation}
	\widetilde{\mathcal H}_1
	=
	\mathcal H_1-\langle\mathcal H_1\rangle.
\end{equation}
The contributions entering the Hamiltonian are given by
\begin{align}
	\mathcal H_0
	&=
	-\frac{m^3\mu^2}{2L^2},
	\\[3pt]
	\langle\epsilon^2\mathcal H_1\rangle
	&=
	\frac{m^5\mu^4}{c^2}
	\left(
	\frac{15}{8L^4}
	-\frac{3}{L^3G}
	\right),
	\displaybreak[3]\\[3pt]
	\langle\epsilon^3\mathcal H_{1.5}\rangle
	&=
	\frac{2\chi m^6\mu^5\cos I}
	{c^3L^3G^2},
	\\[3pt]
	\langle\epsilon^4\mathcal H_{2,\mathrm{sec}}\rangle
	&=
	\frac{m^7\mu^6}{c^4}
	\biggl[
	-\frac{145}{16L^6}
	+\frac{105}{4L^5G}
	-\frac{27}{2L^4G^2}
	\nonumber\\[-2pt]
	&\hspace{1.5cm}
	-\frac{35}{4L^3G^3}
	+\frac{\chi^2(1-3\cos^2 I)}
	{4L^3G^3}
	\biggr].
\end{align}
Here, \(L\) and \(G\) are Delaunay actions \citep[cf.][]{2023dyps.book.....T},
\begin{equation}
	L=m\sqrt{\mu a},
	\qquad
	G=L\sqrt{1-e^2},
	\label{eq:delaunay_variables}
\end{equation}
where \(a\) is the semi-major axis, \(e\) is the eccentricity, \(\mu=\mathcal G M_\bullet\), \(\mathcal G\) is the gravitational constant, \(M_\bullet\) is the mass of Sgr~A*, \(\chi\) is its dimensionless spin, \(m\) is the mass of the star orbiting Sgr~A*, \(c\) is the speed of light, and \(I\) is the mutual inclination between the black hole spin axis and the orbital angular momentum of the star. 

In Eqs.~\eqref{eq:delaunay_variables}, the Delaunay action, \(H\), is still missing, as its definition depends on the choice of reference plane. Choosing the black hole ``equatorial'' plane recovers the standard apsidal and nodal precessions reported in the literature \citep[e.g.][]{2013degn.book.....M, 2026arXiv261007123S}. However, observational orbital elements are naturally defined relative to the plane of the sky, whose normal is the observer's line of sight. We therefore adopt the observer frame, and then
\begin{equation}
	H=G\cos I_\star.
\end{equation}
The secular evolution of the orbital elements, in this frame, follows directly from Hamilton's equations.  

\section{Spin reconstruction under stellar orbital reflection}\label{app:reflection_invariance}
When only astrometric measurements are available, astrometry alone cannot distinguish between \((\omega_\star,\Omega_\star)\) and \((\omega_\star+\pi,\Omega_\star+\pi)\). However, this degeneracy can be broken by including radial velocity measurements, which are particularly sensitive to changes in \(\omega_\star\) \citep{2014ApJ...797...14P, 2022A&A...667A.172D}.

The two solutions produce identical sky-plane astrometric observables, so the same precession rates are inferred for both mirror-image orbital solutions. This allows us to write
\begin{align}
	\dot\omega_\star &= \dot\omega^\prime_\star, \\
	\dot\Omega_\star &= \dot\Omega^\prime_\star, \\
	\dot{I}_\star &= \dot{I}^\prime_\star,
\end{align}
where unprimed quantities refer to the first solution, whereas primed quantities refer to its mirror-image counterpart. Consequently,
\begin{align}
	\dot\psi &= \dot\psi^\prime, \\
	\nu_{\perp} &= \nu_{\perp}^\prime.
\end{align}

The projected spin after orbital reflection satisfies the following equation:
\begin{equation}
	\left(
	\frac{\dot\psi^\prime}{n}
	+4\eta^{3/2}\bar\chi^\prime
	-\frac{3}{2}\eta^2\bar\chi^{\prime\,2}
	\right)
	\left(
	2\eta^{3/2}
	-\frac{3}{2}\eta^2\bar\chi^\prime
	\right)^2
	+\frac{3}{4}\eta^2\left(\frac{\nu^\prime_{\perp}}{n}\right)^2
	=
	0.
\end{equation}
Since \(\dot\psi\) and \(\nu_\perp\) are invariant under the transformation between mirror-image orbital solutions, it is straightforward to see that
\begin{equation}
	\bar\chi^\prime=\bar\chi.
\end{equation}

Following orbital reflection, the dimensionless spin magnitude can be written as
\begin{equation}
	\chi^\prime
	=
	\left(
	\bar\chi^2
	+
	\left(\frac{
		\,\nu_{\perp}/n
	}{
		2\eta^{3/2}-\frac{3}{2}\eta^2\bar\chi
	}
	\right)^2
	\right)^{1/2},
\end{equation}
and is invariant.

The inclination of the black hole spin axis after orbital reflection is given by
\begin{equation}
	\cos I_\bullet^\prime
	=
	\frac{1}{\chi}
	\Biggl(
	\bar\chi\cos I_\star
	+
	\frac{
		\,\dot\Omega_\star\sin^2 I_\star / n
	}{2\eta^{3/2}
		-\frac{3}{2}\eta^2\bar\chi
	}
	\Biggr),
\end{equation}
and is also invariant.

The longitude of the black hole spin, on the other hand, transforms under orbital reflection as \(\Omega_\bullet^\prime = \Omega_\star^\prime - \Omega = \Omega_\bullet + \pi\), where
\begin{equation}
	\begin{aligned}
		\sin\Omega
		&= -\frac{\dot I_\star/n}{
			\chi\sin I_\bullet
			\left(
			2\eta^{3/2}
			- \frac{3}{2}\eta^2\bar\chi
			\right)
		},\\
		\cos\Omega
		&= \frac{\sin I_\star}{\chi\sin I_\bullet}
		\left(
		\bar\chi
		- \frac{\dot\Omega_\star\cos I_\star/n}{
			2\eta^{3/2}
			- \frac{3}{2}\eta^2\bar\chi
		}
		\right).
	\end{aligned}
\end{equation}
Thus, the black hole spin longitude is degenerate.

This allows us to conclude that, without radial velocity measurements, we can recover the spin magnitude and the inclination of the black hole spin axis relative to the line of sight, but cannot uniquely determine its longitude. Radial velocity measurements are needed to distinguish between the two possible black hole spin nodes.

\end{appendix}

\end{document}